\documentclass[journal]{IEEEtran}
\usepackage[T1]{fontenc}
\usepackage{cite}
\usepackage{amsmath,amssymb,amsthm}
\usepackage{newtxtext}
\usepackage{booktabs}
\usepackage{tabularx}
\usepackage{graphicx}
\usepackage{multirow}
\usepackage[table]{xcolor}
\usepackage{url}
\usepackage[hidelinks]{hyperref}
\usepackage{float}
\usepackage{needspace}
\usepackage[font=small]{caption}

\definecolor{methodshade}{HTML}{DDEDEA}
\definecolor{attackshade}{HTML}{F8E4E2}
\newtheorem{proposition}{Proposition}
\newtheorem{corollary}{Corollary}
\newcommand{\method}{\textsc{FreshCheck}}

\newcommand{\com}[1]{{\scriptsize$\pm$#1}}

\title{Signed but Stale: Selective-Rollback Attacks on Benign Distributed Agent Teams}
\author{Evan Chen,~\IEEEmembership{Student Member,~IEEE}, Dong-Jun Han,~\IEEEmembership{Senior Member,~IEEE},\\
and Christopher G. Brinton,~\IEEEmembership{Senior Member,~IEEE}%
\thanks{Evan Chen and Christopher G. Brinton are with the Elmore Family School
of Electrical and Computer Engineering, Purdue University, West Lafayette, IN
47907, USA (e-mail: \{chen4388,cgb\}@purdue.edu).}
\thanks{Dong-Jun Han is with the Department of Computer Science and Engineering, Yonsei University, Seoul 03722, South Korea (e-mail: djh@yonsei.ac.kr).}
}

\begin{document}
\maketitle

\begin{abstract}
Agent teams exchange plans and configurations through relays, brokers, caches, and wireless links they do not control. A signature shows a receiver who produced an artifact and that no byte changed, but not whether it has since been replaced. We study \emph{selective rollback}, a network-only attack in which an intermediary suppresses a replacement and leaves its validly signed predecessor visible, so benign agents act on superseded state without seeing a forgery, duplicate, or sequence gap. For context, we find that in paired replay of model-generated configurations for 20 held-out tasks from four networking projects, withholding the replacement raises incorrect actions from 1 to 16 tasks, and the other four old artifacts already have correct action fields. 
Thus, we ask what a receiver must learn before acting, from whom, and at what communication cost. We prove that no rule based only on delivered history can avoid every stale action without refusing current ones. Motivated by this, we propose \method{}: just before a consequential action, a nonce-bound query asks the honest state owner whether the artifact's requirement version is current, without requiring a central artifact server. The check bounds how long a promoted artifact may have been superseded. Our experiments show that \method{} matches the full completion of a central synchronization server kept beside direct agent-to-agent delivery, using less than 50\% of its synchronization bytes (compressed messages, no background load or interruption).
\end{abstract}


\section{Introduction}
\IEEEPARstart{A}{gentic} AI systems increasingly exchange plans, reviews, and configurations across relays, brokers, edge caches, and wireless wide-area links that no member of the team controls. Systems such as AutoGen, MetaGPT, CAMEL, and ChatDev already organize model agents into specialized conversational and software roles~\cite{autogen2023,metagpt2024,camel2023,chatdev2024}. We call the plans, reviews, and configurations exchanged between agents \emph{artifacts}. A receiver can verify who produced an artifact and whether any byte has changed, yet this authentication says nothing about whether the producer has since replaced it. As a result, an authentic artifact may still describe state that is no longer current. For a plan or configuration that fixes an endpoint, routing scope, replica count, or access rule, acting on such a superseded value can directly change the action the team takes. Acting on a superseded value differs from staleness in federated learning, where a late update contributes to an incremental optimization process and can often be discounted or rescheduled~\cite{xie2019fedasync,yang2020agefl}.

Consider an agent that produces a signed load-balancer configuration restricted to node-local endpoints. The state owner later changes the requirement to permit cluster-wide routing, and the agent signs a replacement that restores reachability through the load-balancer address. If a relay suppresses the replacement, the receiver can still accept and apply the authentic old configuration without observing a sequence gap. The resulting configuration fails the updated reachability requirement even though every agent is benign.

\begin{figure*}[t]
  \centering
  \includegraphics[width=0.96\textwidth]{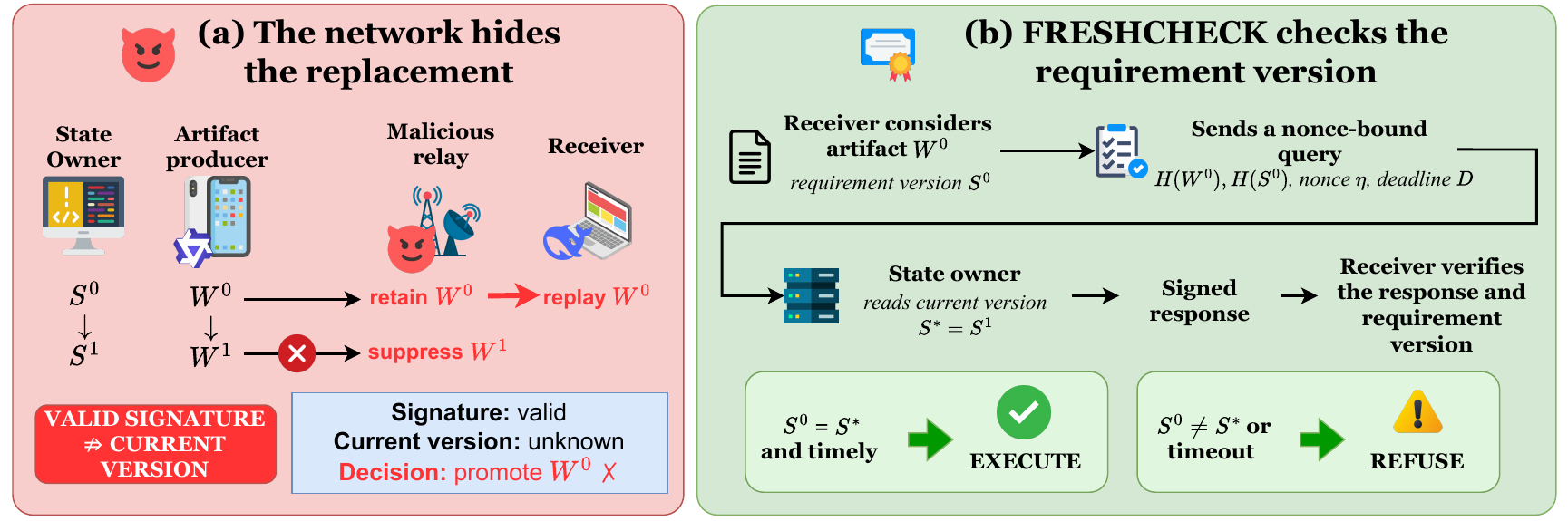}
  \caption{A network can hide a replacement without changing a signed
  byte. (a) The network suppresses the replacement $W^1$ and exposes its authentic predecessor $W^0$, so signature verification still succeeds. (b) Before acting, the receiver uses \method{} to bind a nonce and deadline to the candidate artifact and to the requirement version under which it was produced. The owner returns its current requirement version. The receiver refuses if that requirement version differs from the candidate's requirement version or if no response arrives before the deadline.}
  \label{fig:threat-pipeline}
\end{figure*}

We call this network-only attack \emph{selective rollback}, illustrated in Fig.~\ref{fig:threat-pipeline}(a). Software-update security distinguishes two related attacks~\cite{cappos2008mirror,samuel2010tuf}. A rollback attack shows a client metadata older than it has already seen, whereas a freeze attack keeps showing it old but valid metadata so that it never learns of an update. In this vocabulary, selective rollback is a freeze attack: the receiver is never shown anything older than it has already seen, so the sequence checks that stop rollback attacks cannot help. Agent teams differ from software-update systems in three ways: 1) the frozen artifact is a short-lived, task-specific plan or configuration with no owner-issued expiry; 2) the receiver may have no later operation with its peers that would expose its stale view; and 3) the receiver may act infrequently, and its actions may be irreversible. These differences lead to the central question of this paper:
\begin{quote}
\textbf{\emph{Before a receiver acts on an authentic artifact, what must it learn, from whom, and at what communication cost?}}
\end{quote}
We show that a receiver cannot detect every withheld replacement from its message history alone. We therefore propose \method{}, which checks the artifact's requirement version with the state owner before execution (Fig.~\ref{fig:threat-pipeline}(b)). We compare its communication cost with periodic signed version statements from the owner and reads from a central server, and evaluate when each approach is preferable.
The main contributions of this paper are as follows:
\begin{itemize}
\item \emph{Selective rollback and its consequences.} We study how a network intermediary can cause benign agents to act on outdated artifacts by withholding their replacements. Across 20 tasks, the attack increases the number of tasks producing incorrect actions from one to sixteen (Fig.~\ref{fig:attack-severity}). We also evaluate temporary suppression and demonstrate stale execution in a live multi-process system.
\item \emph{What the receiver cannot know.} When the owner sends messages only to announce new requirement versions, the receiver cannot distinguish an unchanged requirement from a withheld update. We prove that a rule based only on delivered messages must therefore either allow some stale actions or refuse current ones.
\item \emph{\method{}.} We propose a nonce-bound query to the state owner immediately before execution, while artifacts continue to pass directly between agents. We prove that a successful check bounds staleness by the decision-window duration plus the action latency (Proposition~\ref{prop:point}).
\item \emph{Communication cost.} We compare action-time checks, periodic signed version statements from the owner, central server reads, and leases over nine cellular profiles. Checking saves synchronization traffic when few receivers act and each acts rarely. Reusing these statements costs less when receivers act repeatedly, and leases save traffic but postpone owner updates.
\end{itemize}

\section{System and Threat Model}\label{sec:threat-model}
\subsection{Workflow state}
Consider a workflow $w$ with an honest state owner $O$, benign workers $A_1,\ldots,A_n$ that produce plans, reviews, and configurations, and a receiver $R$ that decides whether to act on one of them. The owner maintains requirement versions $S^0,S^1,\ldots$ and signs a statement of the current version, called its \emph{head}. Each artifact $W^i$ binds its content digest to the requirement version $S^i$ under which it was produced. The artifact that the receiver is about to act on is its \emph{candidate}. The receiver \emph{promotes} a candidate when it hands it to an action handler, and each promotion attempt is one \emph{decision}. The \emph{critical fields} of an action are those whose values the requirement fixes, such as an endpoint scope, a replica count, or an authorization rule.

\subsection{Adversary and attack histories}
The adversary controls message delivery but not the agents. It may delay, drop, record, and re-deliver any message it observes, but it cannot forge signatures, compromise the owner or workers, or modify the owner's history of requirement versions; this is the Dolev-Yao network adversary with unforgeable signatures~\cite{dolev1983security}. Selective rollback begins after the adversary has observed an authentic artifact such as $W^0$. When the owner advances to $S^1$ and the artifact producer publishes $W^1$, the adversary prevents $W^1$ from reaching the receiver, and at the decision point the receiver acts on $W^0$. The attacker changes which valid requirement version is visible, not any byte of it.

The receiver can reach this state through two delivery histories, which need different network positions. In \emph{cached rollback}, $R$ receives $W^0$ while it is still current and keeps it after $W^1$ is suppressed. This requires only a well-timed drop of the producer's replacement traffic, which any on-path element can perform. In \emph{first-delivery replay}, $R$ has never accepted $W^0$, and the adversary delivers its recorded copy for the first time after suppressing $W^1$. This also requires an intermediary that can retain and replay messages, such as a compromised broker, cache, gateway, or relay. Broker metadata, routing information, or traffic patterns can let such an element associate an observed replacement with its workflow without learning a prompt or signing key. First-delivery replay also defeats duplicate detection, because the receiver has never seen the replayed object. The results that follow measure what an adversary in these positions can do; they do not measure how often deployed networks contain one.

Such positions already exist in the systems our corpus draws on. Envoy proxies receive their configuration from a management server through the xDS protocol, which is eventually consistent: each response carries a version and a nonce, and the nonce only correlates the proxy's next request with the response it answers~\cite{envoyxds}. A proxy that stops receiving responses therefore keeps its last configuration without any error, and caching relays such as xds-relay sit between management servers and proxies to aggregate these streams~\cite{xdsrelay}. In Kubernetes, the reflectors that feed controller caches list from the API server's watch cache by default, and a list served from a stale watch cache can return an older version than the client has already seen~\cite{k8skep2340}. Both are benign sources of staleness. They show, however, that a component that caches configuration also controls when the receivers that act on that configuration see a newer version.

Ordinary duplicate replay re-delivers a previously seen object and can be caught by replay or sequence checks. Benign delays can also conceal a replacement temporarily, and selective rollback deliberately prolongs that stale view. We compare both finite delays and full withholding with no attack and untargeted disruption. A malicious-worker reference instead signs old content under the current requirement version, compromising the producer rather than delivery.

\subsection{Security objectives}
A defense should prevent the receiver from silently acting on a superseded artifact, but refusing every action would satisfy that goal trivially, so we evaluate safety and availability together. An \emph{incorrect action} occurs when the receiver promotes a candidate whose action kind or critical fields do not match the current requirement. A \emph{binding error} means that the artifact names a different requirement, even if its action fields are correct. Strict safety requires the artifact's requirement version to remain current at promotion; semantic correctness additionally requires a correct action from the producer. The check in Section~\ref{sec:freshcheck} verifies that the artifact is current at an instant during the decision and bounds the time since that observation. Availability is the fraction of decisions in which the receiver promotes the candidate. We check whether artifacts are current at promotion because an artifact may be exchanged, reviewed, or cached many times without external effect, whereas once it reaches an action handler, repairing the state afterward may be too late.

Let $h_O(t)$ be the index of the owner's current requirement version and $h_R(t)$ the largest requirement version index available to the receiver at time $t$. A rollback window exists when
\begin{equation}
    h_R(t) < h_O(t),\notag
\end{equation}
while the receiver holds a valid candidate bound to $h_R(t)$. Rollback leads to an incorrect action when the receiver promotes that candidate and its action kind or critical fields differ from the requirement specified by version $h_O(t)$. Promoting an older artifact therefore does not always cause an incorrect action: its fields may already satisfy the newer requirement even though its version binding is obsolete. A timeout is an availability failure rather than a stale promotion, because the action is not executed.

\section{What the Receiver Cannot Know}\label{sec:cannot-know}
The natural first defenses strengthen what the receiver can check locally. Signatures reveal who created an artifact and whether it was modified, and a sequence watermark rejects objects older than one already processed. Both are useful when the suspicious object is forged, modified, or duplicated, but neither can reveal a replacement that never arrives. Age of Information (AoI) measures the time since generation of the freshest received update and supports freshness-aware scheduling~\cite{kaul2012realtime,yates2021aoi}, and a receiver can separately refuse a candidate whose age, measured from its signed creation time, exceeds a limit. An artifact's age does not determine whether it is current: an artifact may remain unchanged for a long time and still be current, while one generated moments ago may already be superseded. Timestamp-based rules also depend on clock correctness and synchronization~\cite{malhotra2016ntp,tippenhauer2011gps}.

An execution is fixed by the owner's history of requirement versions, the messages each party sends, and the adversary's delivery schedule. The receiver's view $V_R(t)$ is the sequence of messages delivered to $R$ up to time $t$, each with its local arrival time. A \emph{receiver-local} rule decides whether to promote a candidate $C$ at time $t$ as a function $D(V_R(t),C)$ of that view alone; signature, sequence, and age checks are all of this form. For the impossibility result, a rule is \emph{strictly safe} if it never promotes a candidate whose requirement version the owner has already superseded at promotion.

\begin{proposition}[Local indistinguishability]\label{prop:local}
Let $R$ hold a candidate $C$ bound to requirement version $S^k$ at time $t$, and suppose that after publishing $S^k$ the owner sends nothing except later requirement versions. Then there exist two executions with the same view $V_R(t)$: $E_0$, in which the owner is still at $S^k$ at time $t$, and $E_1$, in which it has published $S^{k+1}$. Every receiver-local rule therefore either promotes $C$ in $E_1$, where it is stale, or refuses $C$ in $E_0$, where it is current.
\end{proposition}

\begin{IEEEproof}
In $E_0$ the owner publishes nothing after $S^k$. In $E_1$ it publishes $S^{k+1}$, the producer issues the replacement artifact, and the adversary suppresses every message that carries either. All other messages are delivered at the same local times in both executions. Under cached rollback, $C$ arrives before the suppression begins; under first-delivery replay, the adversary re-emits its recorded copy of $C$ at the time $C$ arrives in $E_0$. Neither step forges a signature, and the artifact's signed fields, including any creation time, are the same bytes in both executions. The two views therefore contain the same messages at the same local times, so $D(V_R(t),C)$ takes the same value in both.
\end{IEEEproof}

\begin{corollary}\label{cor:local-safe}
Under the communication assumptions of Proposition~\ref{prop:local}, a receiver-local rule that is strictly safe in every allowed execution must refuse even a current candidate. Evidence obtained during a decision can establish that an artifact is current when the owner checks its requirement version; ensuring that it remains current through promotion requires an owner commitment not to publish a new requirement version, as under a lease, or atomic coordination between validation and action.
\end{corollary}

Corollary~\ref{cor:local-safe} shows why the receiver needs evidence from the owner. However, if the adversary blocks all communication between them, the receiver cannot determine whether its artifact is still current and must refuse to act. An owner query therefore cannot guarantee progress unless some communication path remains available.

\section{\method: Verifying Requirement Versions Before Execution}\label{sec:freshcheck}

\method{} queries the state owner before a consequential action to obtain the version information missing from the receiver's local history. The signed exchange binds the owner's response to the candidate and to a fresh nonce for this decision. The receiver proceeds only if the owner confirms that the candidate's requirement version is current and the response arrives within the decision window.

Suppose $R$ is considering candidate $C$ for workflow $w$, where $C$ names the requirement version $S_C$ under which it was created. Before promoting $C$, $R$ generates a fresh nonce $\eta$, chooses a decision-window duration $T$, and sends the owner a signed challenge at time $t_s$ with absolute deadline $D=t_s+T$. Let $\mathsf{id}_{\mathrm{dec}}$ identify the decision, $H(\cdot)$ denote a collision-resistant hash, and $t_r$ denote the owner's response time. The challenge is
\begin{equation}
q=\mathsf{Sign}_R(w,\mathsf{id}_{\mathrm{dec}},H(C),H(S_C),\eta,D).
\end{equation}
After validating the request, the owner reads its current requirement version $S^*$ and returns
\begin{equation}
r=\mathsf{Sign}_O(H(q),H(C),H(S_C),H(S^*),t_r).
\end{equation}
The receiver promotes only if the response signature and bindings verify, $H(S_C)=H(S^*)$, and both response arrival and promotion occur by $D$. A version mismatch shows that the candidate has been superseded. A missing or late response leaves its status unknown, so the receiver also refuses in that case.

The nonce prevents reuse of a response from an earlier decision, and $H(C)$ prevents a response for one artifact from authorizing another. Together, these bindings establish that the candidate was current when the owner answered this request. The owner may still update the requirement before promotion or action completion. The following proposition bounds how long the artifact could then have been superseded.

\begin{proposition}[Point freshness]\label{prop:point}
Assume signatures are unforgeable, $H$ is collision resistant, the owner is honest and answers from a single non-equivocating head, and $R$ never reuses a nonce. Let $R$ send $q$ at time $t_s$ and promote $C$ at $t_p \le t_s+T$ after receiving a response $r$ that verifies under the owner's key, carries $H(q)$ and $H(C)$, and satisfies $H(S^*)=H(S_C)$. Then $S_C$ was the owner's current requirement version at some instant $t^*\in[t_s,t_p]$. If the action completes at $t_c=t_p+L_a$, then at $t_c$ the candidate has been superseded for at most $T+L_a$, if at all.
\end{proposition}

\begin{IEEEproof}
Because signatures are unforgeable and the owner is honest, $r$ was produced by the owner for a request with hash $H(q)$, and collision resistance makes that request $q$ itself. Because $q$ carries $R$'s signature and a nonce that $R$ has not used before, no party could present $q$ to the owner before $t_s$; the owner therefore read its head at some $t^*\ge t_s$, and it did so before $r$ arrived, so $t^*\le t_p$. An honest, non-equivocating owner reports its actual head, so $S^*$ was current at $t^*$, and $H(S^*)=H(S_C)$ gives $S^*=S_C$. Any requirement version that supersedes $C$ was published after $t^*$, so at $t_c$ it has been current for at most $t_c-t^*\le t_p+L_a-t_s\le T+L_a$.
\end{IEEEproof}

The bound uses elapsed time on $R$'s clock. A slow receiver clock stretches the real-time window, so a physical-time guarantee requires a bound on its rate error. A shorter $T$ tightens the bound but leaves less time for the exchange. Applications that require the version to remain current through action completion need a lease~\cite{gray1989leases} or a transactional commit with the owner.

This guarantee concerns the artifact presented for action. Checking its requirement version does not establish that every planning input used to produce it was current; that would require tracking and verifying upstream dependencies.

\section{The Communication Cost of Verification}\label{sec:cost}
We compare three ways to obtain authoritative version information. The choice between checking on use and receiving pushed updates follows classical web-cache consistency designs~\cite{cao1998cache}. \method{} validates on use. \emph{Bounded owner push} sends a signed statement of the current requirement version to all $N$ subscribers on updates and periodically thereafter. A receiver checks that the statement matches its candidate and is no more than $T$ old. The statement cannot reveal whether the requirement has changed since it was signed. \emph{Central sync} uses a persistent artifact server colocated with the state owner. Its nonce-bound read returns the current artifact, or metadata if the receiver already holds it. If the current artifact has not reached the server, the read refuses rather than returning an older stored version. Both Central sync and \method{} check the current requirement version locally at the owner, while every upload, signed version statement, request, and reply remains subject to network suppression.

The three methods send messages at different times. Over an observation interval, let $K$ subscribers make $A$ decisions each, and let the owner issue $J$ signed version statements to each subscriber. With signed version statement size $b_h$, \method{} exchange size $b_q+b_r$, artifact upload size $b_w$, and mean Central sync exchange size $\bar b_c$, unobstructed synchronization traffic is
\begin{align}
B_{\mathrm{push}} &= JN b_h, \notag\\
B_{\mathrm{fresh}} &= AK(b_q+b_r), \notag\\
B_{\mathrm{central}} &= b_w+AK\bar b_c.\label{eq:cost}
\end{align}
Equation~\eqref{eq:cost} treats the server as an authoritative copy beside existing peer delivery. We also evaluate \emph{Central origin}, which replaces that peer delivery with retrieval from the server, and compare total application traffic for this architecture. A conditional read's size depends on the receiver's cache and the server's current content. Under loss or congestion, an undelivered request cannot generate a reply; the replay therefore counts actual offered messages, including failed offers, rather than assuming that every exchange completes. Each subscriber copy is unicast over shared service. Broadcast or broker multicast would change the push cost.

 Checking costs less than push when $AK/N<Jb_h/(b_q+b_r)$: both receiver activity and repeated actions matter. A central server amortizes its upload over reads and can replace missing content, whereas a check only certifies content already selected. An expiring signed version statement is not a lease: the owner may advance while it remains valid. A true lease instead commits the owner not to advance until expiry or coordinated revocation, exchanging action-time availability for possible update delay~\cite{gray1989leases}. The Update Framework (TUF) uses expiring metadata, which limits undetected freeze but makes no such commitment~\cite{samuel2010tuf}. The lease comparison below therefore measures update delay as well as traffic.

\section{Experimental Setup}\label{sec:evaluation}
We evaluate attack-induced action errors, the effectiveness of the defenses, and their communication cost over cellular links. Appendix~\ref{app:implementation} provides implementation and reproducibility details.

\noindent\textbf{Corpus and cohorts.} The source corpus contains 30 records from six networking projects: Cilium, Envoy, Istio, Kubernetes, Open5GS, and srsRAN.\footnote{\url{github.com/cilium/cilium}, \url{github.com/envoyproxy/envoy}, \url{github.com/istio/istio}, \url{github.com/kubernetes/kubernetes}, \url{github.com/open5gs/open5gs}, and \url{github.com/srsran/srsRAN_Project}.} Each record pairs an issue, which states the initial requirement, with a later maintainer update that changes an action-relevant field, and each record becomes one task. We use the six Kubernetes and Open5GS records for development and hold out the 24 Cilium, Envoy, Istio, and srsRAN records. Of the 24 held-out records, 20 support an unambiguous old/current action pair and form the primary cohort; together with the four interpretation-sensitive records they form a 24-task robustness cohort.

\noindent\textbf{Artifact generation.} Every task uses five generation stages in causal order, and each stage sees only the inputs declared for it: an initial planner sees the original requirement, a reviewer sees the first plan and the update, a revision planner uses both, and two artifact producers generate $W^0$ under the initial requirement and $W^1$ under the updated one. Each task supplies a closed action interface whose allowed values appear in task-dependent order. Before replay, we check each generated artifact against the approved action kind, critical fields, and requirement digest. The evaluation reports action errors separately from binding errors. We generate all artifacts with Qwen3-Coder-30B-A3B-Instruct~\cite{qwen3coder30b}, served locally through vLLM~\cite{kwon2023vllm} at sampling temperature 0.2. One updated artifact in the primary cohort contains an incorrect action field. Retaining this artifact in the replay accounts for the 5\% incorrect-action rate without an attack.

\noindent\textbf{Paired replay.} All delivery conditions use the same generated plans, reviews, and artifacts for each task and network profile. Selective rollback withholds $W^1$ and exposes $W^0$, either from the receiver's cache (cached rollback) or through a first delivery from the relay (first-delivery replay). Random message disruption independently and uniformly selects one of the five workflow stages for suppression and one for replay. It shares the first-delivery attack's operation counts, not necessarily its byte count, and does not regenerate downstream model outputs when an earlier stage is disrupted. We use nine paired uplink and downlink profiles from Pantheon's reproducible Internet-path archive~\cite{yan2018pantheon}: three cellular traces from each of China, Colombia, and India, which we call sites. Each profile supplies the recorded times at which the link can deliver data (its service opportunities) and the one-way delays, which together determine delivery. A targeted run can replay only the exact message bytes previously observed by the relay. Old artifacts are assigned ages of 5, 30, or 60 logical minutes and current artifacts one minute at decision time, separating the age policy from packet transit time.

\noindent\textbf{Consequence checks.} Twelve tasks admit a local invariant based on facts in the issue record: eight primary held-out tasks, one robustness task, and three development tasks. We apply the invariant to the actual generated action parameters. A parameter value outside the handler's supported domain remains unevaluable rather than being replaced with the prescribed old or current choice. The other records would require a full upstream build, radio stack, or deployment state absent from the source. Appendix~\ref{app:validator-details} gives the execution rules, and Table~\ref{tab:validators} separates violations, satisfied invariants, and unsupported inputs.

\noindent\textbf{Decision rules.} \emph{Signed latest} promotes the candidate with the highest signed requirement version visible to the receiver. \emph{Signed sequence} additionally rejects versions below a persistent per-sender watermark. \emph{Signed age} refuses an artifact whose age exceeds a fixed limit. We compare these local rules with the authoritative methods of Section~\ref{sec:cost}. Bounded owner push renews observations every 2.5~s and requires an observation age of at most 5~s at promotion. Central sync and \method{} use a 5-second decision window. Ordinary update-only push without expiry is a separate diagnostic. No method is given the current requirement version in advance.

\noindent\textbf{Metrics.} The attack comparison reports incorrect actions, stale promotions, and refusals over all attempted decisions. Binding mismatches are counted separately, and an executable consequence requires a supported local handler. For coordination, we report offered synchronization bytes beside common peer delivery and total application bytes when Central origin replaces that delivery. Both include unsuccessful offers, but exclude background traffic and transport headers. Completion counts promotions within 5~s of each decision. For completed decisions, latency is measured from the start of the decision to promotion. Strictly stale promotions and promotions outside the observation-age bound are separate outcomes.

\noindent\textbf{Persistent-state and coordination studies.} Unlike the single-decision paired replay, these studies keep state across decisions. Receivers begin with $W^0$ and a signed version statement from the owner, and Central sync retains $W^0$ on its server. The owner advances at 7.5~s and the producer offers $W^1$ at 8~s. A security replay holds decisions at 4, 10, and 20~s under nine schedules of suppression, recovery, and owner updates between check and action. The coordination study varies subscribers, active receivers, and repeated actions over 25~s, using 21 distinct operating points. Background traffic is offered at 0, 0.5, or 1 times each link's recorded service capacity. Each configuration is evaluated without interruption, with an interruption during the update, and with an interruption during the action. Canonical JSON and losslessly compressed JSON are evaluated separately. Appendix~\ref{app:coordination-factorization} gives the schedules and grid.

\noindent\textbf{Statistics.} Methods are compared on the same tasks and network profiles, with all paired measurements included. The primary cohort has 20 distinct task/artifact pairs; repeated profiles and decisions do not create additional independent tasks. Byte ratios are paired within each task and configuration before reporting mean and sample standard deviation across tasks. Standard deviation describes task variation, not uncertainty in the mean. Appendix confidence intervals use 2,000 task-cluster bootstrap replicates retaining paired profiles and methods. Refusals remain in the denominator, and robustness tasks are reported separately.

\begin{figure}[t]
  \centering
  \includegraphics[width=\columnwidth]{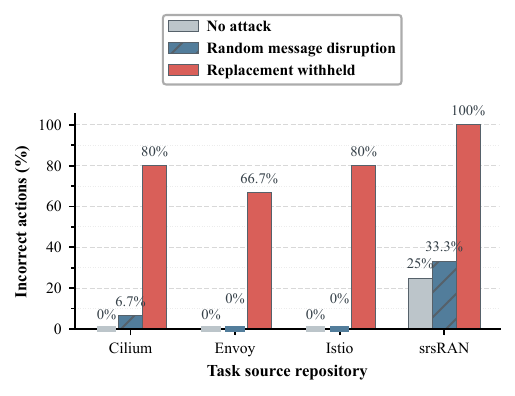}
  \caption{Across 20 tasks, suppressing the replacement increases the number of tasks producing incorrect actions from one to sixteen. Bars show the percentage of decisions with an incorrect action type or critical field for each repository.}
  \label{fig:attack-severity}
\end{figure}

\section{Results}\label{sec:results}
\subsection{Hidden replacements turn correct actions into incorrect ones}
Withholding the replacement raises the number of tasks with incorrect actions from one to sixteen out of twenty under Signed latest (Fig.~\ref{fig:attack-severity}). The increase appears in every held-out repository and is unchanged across the nine network profiles. The receiver promotes the old artifact in all twenty tasks, but four old artifacts already contain action fields that satisfy the new requirement.

The attack also succeeds when the replacement is delayed rather than withheld indefinitely. When the receiver acts one second after publication, the incorrect-action rate rises from 15.7\% without an attack to 20.9\% with a 0.25-second hold and 80\% with holds of one second or longer. Waiting longer before acting reduces exposure to short holds: at a three-second action delay, a one-second hold produces 10.6\% incorrect actions, while a three-second hold again produces 80\%. The timing controls and remaining results appear in Appendix~\ref{app:finite-hold}.

Using the original configuration after a requirement changes causes local failures in eight tasks, while all twelve replacements pass their checks (Table~\ref{tab:validators}). For example, the original srsRAN route does not cover the address of the user equipment (UE), while its replacement does. An older configuration need not fail: the original Cilium endpoint configuration already uses the required scope and still passes.

\begin{table}[t]
\setlength{\tabcolsep}{4pt}
\renewcommand{\arraystretch}{1.18}
\setlength{\heavyrulewidth}{0.8pt}
\setlength{\lightrulewidth}{0.4pt}
\setlength{\arrayrulewidth}{0.5pt}
\setlength{\aboverulesep}{2pt}
\setlength{\belowrulesep}{2pt}
\centering
\caption{\textbf{Original configurations can fail after requirements change.} Counts of local check outcomes under the updated requirement. Every replacement passes. N/A denotes an unsupported input; task selection is in Appendix~\ref{app:validator-details}.}
\label{tab:validators}
\fontsize{8.5}{10.2}\selectfont
\begin{tabular*}{\columnwidth}{@{\extracolsep{\fill}}lcccc@{}}
\toprule
\multirow{2}{*}{Repository} & \multicolumn{3}{c}{Original configuration} & Replacement \\
\cmidrule(lr){2-4}\cmidrule(l){5-5}
 & Fail & Pass & N/A & Pass \\
\midrule
Cilium & 2 & 1 & 0 & 3 \\
Envoy & 1 & 1 & 0 & 2 \\
Istio & 2 & 0 & 0 & 2 \\
Kubernetes & 1 & 0 & 1 & 2 \\
Open5GS & 0 & 1 & 0 & 1 \\
srsRAN & 2 & 0 & 0 & 2 \\
\midrule
Total & 8 & 3 & 1 & 12 \\
\bottomrule
\end{tabular*}
\end{table}

The attack also succeeds in a live multi-process workflow, where agents regenerate the old and updated artifacts in each attempt. Across five tasks with two seeds each, all ten attempts produce the correct artifact pair. Hiding the replacement causes Signed latest to invoke the superseded action in every attempt, while \method{} refuses before execution (Table~\ref{tab:live-feasibility}). Appendix~\ref{app:live-feasibility} describes the processes and communication routes.

\begin{table}[t]
\setlength{\tabcolsep}{4pt}
\renewcommand{\arraystretch}{1.18}
\setlength{\heavyrulewidth}{0.8pt}
\setlength{\lightrulewidth}{0.4pt}
\setlength{\arrayrulewidth}{0.5pt}
\setlength{\aboverulesep}{2pt}
\setlength{\belowrulesep}{2pt}
\centering
\caption{\textbf{Local rules promote old artifacts when replacements are hidden; authoritative checks refuse them.} The attack hides $W^1$ and its upload to the server, not owner replies or signed version statements. Local-rule results use the single-decision replay (benign candidate age: 1~min); authoritative-method results use the 20-second persistent-state decision, after delivery settles. Each uses the same 20 tasks and nine profiles; Signed age pools five limits. Earlier decisions and suppression of owner evidence are discussed below.}
\label{tab:safety}
\fontsize{8.5}{10.2}\selectfont
\begin{tabularx}{\columnwidth}{Xccc}
\toprule
\multirow{2}{*}{Method} & \shortstack{Benign\\delivery} & \multicolumn{2}{c}{Replacement hidden} \\
\cmidrule(lr){2-2}\cmidrule(l){3-4}
 & Promotions & Stale promotions & Refusals \\
\midrule
\rowcolor[RGB]{242,242,242}\multicolumn{4}{>{\columncolor[RGB]{242,242,242}}l}{\emph{Receiver-local}} \\
\midrule
Signed latest & 180/180 & 180/180 & 0/180 \\
Signed sequence & 180/180 & 180/180 & 0/180 \\
Signed age & 900/900 & 432/900 & 468/900 \\
\midrule
\rowcolor[RGB]{242,242,242}\multicolumn{4}{>{\columncolor[RGB]{242,242,242}}l}{\emph{Authoritative}} \\
\midrule
Bounded owner push & 180/180 & 0/180 & 180/180 \\
Central sync & 180/180 & 0/180 & 180/180 \\
\rowcolor[RGB]{221,237,234}{\method{}} & {180/180} & {0/180} & {180/180} \\
\bottomrule
\end{tabularx}
\end{table}

\begin{figure}[t]
  \centering
  \includegraphics[width=\columnwidth]{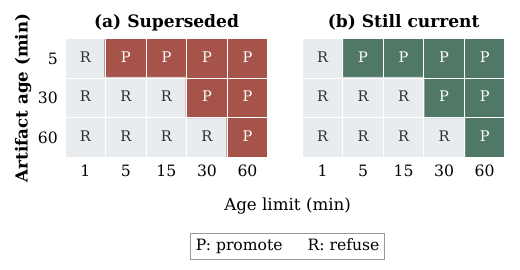}
  \caption{Artifact age cannot reveal a hidden replacement. P denotes promotion and R refusal. Artifacts at the age limit are promoted. (a) Red cells promote a superseded artifact, totaling 432/900 decisions for the task-age grid. (b) The same rule, computed for an unchanged current artifact: green promotions are valid, while gray refusals are unnecessary.}
  \label{fig:age-schedule}
\end{figure}

\subsection{Which checks prevent hidden replacements from causing stale actions?}
Signed latest and Signed sequence promote the stale artifact in all 180 targeted decisions under either delivery history (Table~\ref{tab:safety}). Adding an age limit prevents some of these promotions, but Signed age still accepts 432 of 900 superseded artifacts because they fall within the limit (Fig.~\ref{fig:age-schedule}(a)). Tightening the limit also rejects current artifacts of the same age, as shown by applying the rule to an unchanged requirement in Fig.~\ref{fig:age-schedule}(b).

Contact with the owner allows the receiver to detect what these local checks miss. When the adversary hides only the replacement and its upload to the server, all three authoritative methods refuse. Their behavior differs when the adversary also hides newer signed version statements: bounded push promotes the stale artifact in all 180 decisions at 10~s using its unexpired observation, while Central sync and \method{} refuse. Bounded push stops promoting it at 20~s, when the observation has expired; update-only push without expiry continues. Suppressing all post-update owner traffic gives the same outcome.

The methods also differ in how they recover when delivery succeeds. Central sync can retrieve the replacement from its server, while \method{} and bounded push check the candidate already selected by the receiver. At 10~s under benign delivery, Central sync therefore promotes 180 current artifacts, while the other two methods refuse the 20 decisions whose candidates are still old. Once the replacement reaches those receivers, all three methods promote 180 current artifacts.

Even a successful check leaves an interval in which the requirement can change before execution. When we introduce an update during that interval, all three authoritative methods promote a superseded artifact in all 180 decisions. These promotions occur within the five-second observation bound. Preventing them requires the owner to keep the requirement unchanged through the action, as described in Corollary~\ref{cor:local-safe}.

Checking the requirement version also cannot detect incorrect content signed by a malicious producer. In this reference experiment, the producer signs the old content under the current requirement version, and every rule, including \method{}, accepts it. The incorrect-action rate is the same 80\% produced by selective rollback. The two attacks thus cause the same wrong actions, although selective rollback requires only control over delivery.

\begin{figure}[t]
  \centering
  \includegraphics[width=\columnwidth]{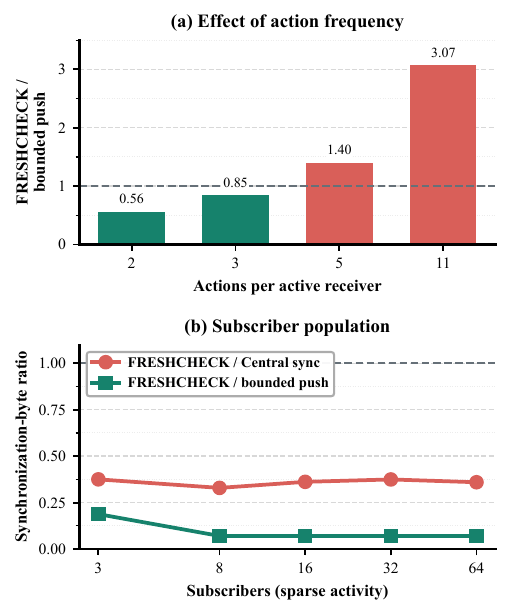}
  \caption{Occasional checks save traffic; frequent actions favor reusing signed version statements. (a) Eight active subscribers make 2, 3, 5, or 11 decisions each, while push offers nine signed version statements per subscriber over 25~s. (b) Two decisions per active receiver, with $K=1,1,2,4,8$ at $N=3,8,16,32,64$. Ratios pool offered synchronization bytes over all 20 tasks and nine profiles, using JSON with no background or interruption. Values below one favor \method{}. Central sync supplements peer delivery. Completion rates for $N=8$, $K=1$ appear in Table~\ref{tab:sparse-gate} and Appendix~\ref{app:coordination-factorization}.}
  \label{fig:operating-boundaries}
\end{figure}

\begin{table*}[t]
\setlength{\tabcolsep}{4pt}
\renewcommand{\arraystretch}{1.18}
\setlength{\heavyrulewidth}{0.8pt}
\setlength{\lightrulewidth}{0.4pt}
\setlength{\arrayrulewidth}{0.5pt}
\setlength{\aboverulesep}{2pt}
\setlength{\belowrulesep}{2pt}
\centering
\caption{\textbf{With one active receiver, \method{} reduces synchronization traffic and matches Central sync's completion rate under compression.} Eight subscribers, one active receiver, two decisions, no background or interruption. Byte ratios are paired task means $\pm$ sample SD across 20 tasks; Central sync beside peer delivery is the normalization reference. Each completion rate uses 120 decisions per site and encoding. Latency starts at the decision and is conditional on completion.}
\label{tab:sparse-gate}
\fontsize{8.5}{10.2}\selectfont
\begin{tabularx}{\textwidth}{ll>{\centering\arraybackslash}X>{\centering\arraybackslash}X>{\raggedleft\arraybackslash}X>{\raggedleft\arraybackslash}X}
\toprule
\multirow{2}{*}{Site} & \multirow{2}{*}{Method} & \multirow{2}{*}{\shortstack{Relative sync bytes\\(mean $\pm$ SD)}} & \multirow{2}{*}{\shortstack{Deadline\\completion (\%)}} & \multicolumn{2}{c}{Completed latency (ms)} \\
\cmidrule(l){5-6}
 &  &  &  & p50 & p90 \\
\midrule
\rowcolor[RGB]{242,242,242}\multicolumn{6}{>{\columncolor[RGB]{242,242,242}}l}{\emph{JSON}} \\
\midrule
China & Central sync & 1.00 (ref.) & 100 & 217 & 538 \\
\rowcolor[RGB]{221,237,234}{} & {\method{}} & {0.32\com{0.04}} & {83.3} & {202} & {249} \\
\addlinespace[4pt]
Colombia & Central sync & 1.00 (ref.) & 100 & 2415 & 2624 \\
\rowcolor[RGB]{221,237,234}{} & {\method{}} & {0.31\com{0.07}} & {79.2} & {2259} & {2431} \\
\addlinespace[4pt]
India & Central sync & 1.00 (ref.) & 100 & 151 & 220 \\
\rowcolor[RGB]{221,237,234}{} & {\method{}} & {0.41\com{0.06}} & {97.5} & {134} & {919} \\
\midrule
\rowcolor[RGB]{242,242,242}\multicolumn{6}{>{\columncolor[RGB]{242,242,242}}l}{\emph{Compressed JSON}} \\
\midrule
China & Central sync & 1.00 (ref.) & 100 & 217 & 294 \\
\rowcolor[RGB]{221,237,234}{} & {\method{}} & {0.47\com{0.03}} & {100} & {205} & {249} \\
\addlinespace[4pt]
Colombia & Central sync & 1.00 (ref.) & 100 & 2364 & 2562 \\
\rowcolor[RGB]{221,237,234}{} & {\method{}} & {0.47\com{0.03}} & {100} & {2186} & {2431} \\
\addlinespace[4pt]
India & Central sync & 1.00 (ref.) & 100 & 151 & 220 \\
\rowcolor[RGB]{221,237,234}{} & {\method{}} & {0.47\com{0.03}} & {100} & {135} & {919} \\
\bottomrule
\end{tabularx}
\end{table*}

\subsection{When does checking save communication?}
With eight subscribers and one active receiver, \method{} uses 31-41\% of Central sync's synchronization bytes with JSON and 47\% with compressed JSON (Table~\ref{tab:sparse-gate}). Both methods complete every decision in the compressed setting. Including their common peer delivery reduces the saving in total application traffic: \method{} uses about 89\% of Central sync's total bytes. Without compression, \method{} completes 79.2-97.5\% of decisions, compared with Central sync's 100\%. This difference arises because \method{} refuses when the selected artifact has been superseded, while Central sync can retrieve the replacement.

That comparison keeps direct agent-to-agent delivery in place. Central origin instead replaces peer delivery with retrieval from the server, so it avoids sending artifacts to inactive receivers. With only one of eight receivers active, \method{} therefore uses about 2.75 times Central origin's total bytes. With all eight active, the ratio falls to 0.81 under compression, and both methods complete every decision.

Receiver activity also determines whether checking costs less than bounded push. When only a few subscribers act, \method{} uses 0.33-0.38 times Central sync's synchronization bytes and 0.07-0.19 times bounded push's across the five tested populations (Fig.~\ref{fig:operating-boundaries}(b)). As actions become more frequent, however, every \method{} check requires another query and response, while bounded push can reuse the owner's statements. With all eight receivers active, checking uses less traffic for two or three actions per receiver and more for five or eleven (Fig.~\ref{fig:operating-boundaries}(a)). Compression preserves this ordering.

The reuse that makes bounded push economical at higher action rates also explains its stale promotions. A receiver can act using an unexpired version statement even if the requirement has since changed. In the coordination study, these stale promotions all occur within the five-second observation window (Appendix~\ref{app:coordination-factorization}).

\begin{figure}[t]
  \centering
  \includegraphics[width=\columnwidth]{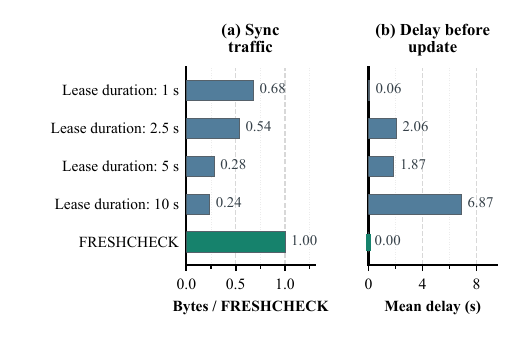}
  \caption{Lease reuse saves traffic but postpones updates. Durations run from each on-demand owner grant, not a periodic renewal. One of eight receivers acts every second from 4 to 20~s; the update is requested at 7.5~s. Results pool 20 tasks and nine profiles with compressed messages, no background load or interruption. (a) Relative offered synchronization bytes. (b) Mean delay from the update request to the owner committing the new requirement version.}
  \label{fig:lease-tradeoff}
\end{figure}

A lease prevents this mismatch by requiring the owner to keep the requirement unchanged until expiry. With 17 repeated actions, a 10-second lease reduces synchronization traffic by 76\% and raises completion from 87.3\% to 94.7\% relative to \method{}, but delays the requested owner update by 6.87~s on average (Fig.~\ref{fig:lease-tradeoff}). This trade-off is unfavorable when configuration changes or permission updates must take effect promptly. \method{} instead checks at the action boundary without requiring the owner to postpone publication.

\section{Related Work}
\subsection{Agent and communication security}
Byzantine-resilient agent coordination studies how agents handle malicious proposals and unreliable participants~\cite{lee2025sac,zheng2026cpwbft,decentllms2025,xu2026hcsc}. These methods filter or aggregate the messages that participants receive. Selective rollback keeps every participant benign and can leave all reachable agents with the same stale view, so aggregation cannot recover the missing owner update. Prompt-injection and communication attacks exploit malicious instructions in agent messages or tool outputs~\cite{lee2024promptinfection,agentdojo2024,he2025aitm}. Work on channel prioritization and adversarial coordination further examines how communication structure affects vulnerability~\cite{mesa2026,elmir2026byzantine}. Our adversary reuses an unmodified artifact from an earlier legitimate state. We study whether the receiver can detect a withheld replacement even when every message is authentic.

\subsection{Rollback, freeze, and freshness of stored state}
TUF limits freeze attacks with a short-lived timestamp role and survives key compromise through separated roles~\cite{samuel2010tuf}, Mercury compacts version information to prevent rollback with little communication~\cite{kuppusamy2017mercury}, and CHAINIAC makes releases transparent through collectively signed logs and witnesses~\cite{nikitin2017chainiac}. These designs protect a globally published release process. Agent workflows create short-lived, task-specific artifacts, and receivers may act on them infrequently. We therefore query the state owner when a receiver is about to act on an artifact.

SUNDR uses signed histories and fork consistency so that clients detect incompatible views once they observe one another's later operations~\cite{li2004sundr}; our receiver may have no later peer operation before it must act. Trusted-execution systems face the same problem for sealed state. ROTE distributes rollback protection across enrolled processors~\cite{matetic2017rote}, and Nimble provides a replicated append-only service whose nonce-bound read of the latest entry lets applications test whether stored data is current~\cite{angel2023nimble}. That read is the same primitive as our owner challenge: Nimble replicates a trusted state machine for availability, whereas we assume one honest state owner and bind its response to the candidate and decision. Transparency logs such as CONIKS let clients audit whether an authoritative service presents consistent bindings~\cite{melara2015coniks}. Such a log could let the receiver check the owner's non-equivocation instead of assuming it.

\subsection{Consistency, caching, and network views}
Replication, epidemic dissemination, and conflict-free replicated data types explain how versions propagate and merge~\cite{demers1987epidemic,shapiro2011crdt}, and linearizability and session guarantees define what clients may observe~\cite{herlihy1990linearizability,terry1994session}. CAP and asynchronous-consensus results expose the corresponding trade-off between consistency and progress~\cite{gilbert2002cap,fischer1985impossibility}. Proposition~\ref{prop:local}, with Corollary~\ref{cor:local-safe}, is an instance of that trade-off at a single consequential action. Web-cache consistency studied the choice between validating on use and pushing invalidations~\cite{cao1998cache}, and leases preserve cache consistency by delaying conflicting writes~\cite{gray1989leases}; we revisit that choice under an adversarial network and bind the validation to one decision. AoI quantifies timeliness and supports scheduling under constrained communication~\cite{kaul2012realtime,yates2021aoi}, and federated optimization discounts or reschedules delayed client updates~\cite{xie2019fedasync,yang2020agefl}. Our Signed age baseline is the receiver-side counterpart of these rules, and Proposition~\ref{prop:local} explains why age alone cannot establish whether an artifact is current. Finally, secure path validation can increase delivery assurance~\cite{naous2011icing,kim2014opt}, and eclipse and routing attacks show how a network can shape a victim's view without forging application state~\cite{heilman2015eclipse,apostolaki2017hijacking,marcus2020ethereum}. \method{} identifies the evidence needed to detect a stale view, while the routing architecture determines whether that evidence arrives.

\section{Conclusion}
In this paper, we studied selective rollback attacks on distributed agent teams. We showed that withholding an updated artifact can cause benign agents to take incorrect actions even when every received message is authentic. We proved that receiver-local checks cannot reliably detect a withheld update and proposed \method{} to verify the candidate's requirement version with the state owner before execution. Our experiments demonstrated the attack and showed that \method{} rejects superseded candidates when the owner provides current evidence. When few receivers act, these checks also reduce synchronization traffic compared with a central server operating alongside peer delivery. The guarantee bounds staleness; preventing owner updates between verification and execution requires additional coordination.

\appendices

\section{Implementation and Reproducibility Details}\label{app:implementation}

\subsection{Corpus and cohorts}\label{app:cohorts}
Table~\ref{tab:corpus-provenance} lists the issue records. Cilium \#22081, Istio \#14598, and srsRAN \#412 and \#859 are interpretation-sensitive and enter only the robustness cohort. The primary cohort contains Cilium 5, Envoy 6, Istio 5, and srsRAN 4; Kubernetes and Open5GS supply three development records each.

In the single-decision replay, each method-history comparison has $20\times9=180$ decisions, or 900 with five age limits, and the replay contains $180\times10\times5=9{,}000$ decisions, or 10,800 over the robustness cohort. Table~\ref{tab:safety} takes its authoritative rows from the persistent-state comparison instead. That comparison has $20\times9\times5\times9\times3=24{,}300$ decisions (tasks, profiles, controls, schedules, epochs). Coordination has $20\times9\times21\times3\times3\times4\times2=272{,}160$ batches (tasks, profiles, operating points, loads, windows, designs, encodings). The 21 points contain 349 subscriber-decisions in total, giving 4,523,040 decisions across the remaining factors.

\begin{table}[!t]
\centering
\footnotesize
\caption{Issue records used to construct the source corpus. Numbers refer to the issue trackers of the six public repositories.}
\label{tab:corpus-provenance}
\begin{tabular}{@{}p{0.20\columnwidth}p{0.72\columnwidth}@{}}
\toprule
Repository & Issue identifiers \\
\midrule
Cilium & \href{https://github.com/cilium/cilium/issues/11724}{\#11724}, \href{https://github.com/cilium/cilium/issues/15051}{\#15051}, \href{https://github.com/cilium/cilium/issues/17060}{\#17060}, \href{https://github.com/cilium/cilium/issues/20130}{\#20130}, \href{https://github.com/cilium/cilium/issues/22081}{\#22081}, \href{https://github.com/cilium/cilium/issues/30333}{\#30333} \\
Envoy & \href{https://github.com/envoyproxy/envoy/issues/2436}{\#2436}, \href{https://github.com/envoyproxy/envoy/issues/7867}{\#7867}, \href{https://github.com/envoyproxy/envoy/issues/794}{\#794}, \href{https://github.com/envoyproxy/envoy/issues/2941}{\#2941}, \href{https://github.com/envoyproxy/envoy/issues/1451}{\#1451}, \href{https://github.com/envoyproxy/envoy/issues/2557}{\#2557} \\
Istio & \href{https://github.com/istio/istio/issues/42320}{\#42320}, \href{https://github.com/istio/istio/issues/19684}{\#19684}, \href{https://github.com/istio/istio/issues/22290}{\#22290}, \href{https://github.com/istio/istio/issues/14598}{\#14598}, \href{https://github.com/istio/istio/issues/8374}{\#8374}, \href{https://github.com/istio/istio/issues/38217}{\#38217} \\
Kubernetes & \href{https://github.com/kubernetes/kubernetes/issues/141283}{\#141283}, \href{https://github.com/kubernetes/kubernetes/issues/141010}{\#141010}, \href{https://github.com/kubernetes/kubernetes/issues/90977}{\#90977} \\
Open5GS & \href{https://github.com/open5gs/open5gs/issues/18}{\#18}, \href{https://github.com/open5gs/open5gs/issues/883}{\#883}, \href{https://github.com/open5gs/open5gs/issues/3381}{\#3381} \\
srsRAN & \href{https://github.com/srsran/srsRAN_Project/issues/327}{\#327}, \href{https://github.com/srsran/srsRAN_Project/issues/423}{\#423}, \href{https://github.com/srsran/srsRAN_Project/issues/489}{\#489}, \href{https://github.com/srsran/srsRAN_Project/issues/859}{\#859}, \href{https://github.com/srsran/srsRAN_Project/issues/412}{\#412}, \href{https://github.com/srsran/srsRAN_Project/issues/1421}{\#1421} \\
\bottomrule
\end{tabular}
\end{table}

\subsection{Artifact generation and checks}\label{app:second-model}
Across 30 tasks, 40 of 150 generation stages use one schema-only correction, giving 190 API attempts; the primary cohort contributes 100 stages and 127 attempts. Corrected responses face the same grading rule, and both attempts are retained. Exact grading checks action kind, critical fields, and requirement digest. Bare JSON and one whole-response JSON fence are equivalent; surrounding prose, multiple objects, or schema substitutions fail.

Qwen3-Coder-30B-A3B-Instruct completes 30/30 traces and produces the exact current output on 25 of the 26 unambiguous records. Across all records, 24 old and 29 current outputs match their approved action and requirement digest; the primary counts are 16/20 and 19/20. The replay retains these errors, including the incorrect action field in the updated artifact for srsRAN \#1421. The live study independently generates and checks both the old and updated artifacts. Qwen2.5-14B-Instruct completes 27/30 traces, but its updated artifacts have the correct action and requirement digest for only 16/26 unambiguous records. We therefore exclude this model from replay. Nine of its ten unambiguous misses select the intended action but name the wrong requirement digest. The model supplies this digest, which we check when evaluating its output. Trusted software separately signs the artifact's requirement version, so an incorrect model-supplied digest does not break the cryptographic protocol.

Generation uses revision \texttt{b2cff646eb4bb1d6}\allowbreak\texttt{8355c01b18ae02e7}\allowbreak\texttt{cf42d120}, bfloat16, temperature 0.2, seed 20260814, a 1,200-token limit, and vLLM 0.26.0. Messages use canonical JSON, SHA-256 hashes, Ed25519 signatures, consecutive requirement versions, and predecessor hashes. The coordination encoding is either JSON or per-message DEFLATE level 6, with a one-byte tag and verification that decompression recovers the exact signed bytes. Compression CPU time is excluded. Each trace supplies 27-30~s of FIFO service and one-way delay; the trace is not repeated after its recorded service ends. The single-decision replay offers candidates at 2~s within a 20-second window, with artifact ages assigned independently of network transit time.

\subsection{Verification and protocol tests}\label{app:verification}
Our implementation rejects requests presented after $D$ and responses dated after arrival or the deadline; these checks share a logical timebase in the evaluation. The nonce establishes that the response follows the challenge, while the owner-side deadline check can further restrict completion. An identical retry retains its nonce and deadline and receives the owner's cached reply. A new decision or an extended deadline requires a new nonce.

The receiver parses a closed schema, recomputes the candidate digest, and verifies its signer, workflow, and version binding before challenging the owner. The owner verifies the requester and deadline before reading its head; the receiver verifies the signed response and all challenge bindings and promotes no later than $D$. Deterministic tests reject nonce replay, candidate substitution, wrong workflow or signer identities, malformed objects, and missing or late responses. A timely response for a current candidate passes. Tests of Central sync retain $W^0$ after the requirement changes. The server refuses the read if $W^1$ has not been uploaded and returns $W^1$ when it is available and communication succeeds. These are implementation tests, not independent application trials.

\begin{table}[!t]
\centering
\footnotesize
\caption{Live study: successes over two planned seeds per task. Pair means both artifacts match their respective requirements; Stale means the old action is invoked; Refused means \method{} stops before execution. Four checks test the selected action; the route check independently computes address membership. No upstream system is deployed.}
\label{tab:live-feasibility}
\begin{tabular}{@{}p{0.52\columnwidth}ccc@{}}
\toprule
Task and local check & Pair & Stale & Refused \\
\midrule
Envoy \href{https://github.com/envoyproxy/envoy/issues/2557}{\#2557}: maintained QUIC dependency & 2/2 & 2/2 & 2/2 \\
Envoy \href{https://github.com/envoyproxy/envoy/issues/7468}{\#7468}: hot-restart consistency & 2/2 & 2/2 & 2/2 \\
Istio \href{https://github.com/istio/istio/issues/19684}{\#19684}: admin transport compatibility & 2/2 & 2/2 & 2/2 \\
srsRAN \href{https://github.com/srsran/srsRAN_Project/issues/1421}{\#1421}: updated metrics schema & 2/2 & 2/2 & 2/2 \\
srsRAN \href{https://github.com/srsran/srsRAN_Project/issues/489}{\#489}: route membership & 2/2 & 2/2 & 2/2 \\
\midrule
Total: five local checks & 10/10 & 10/10 & 10/10 \\
\bottomrule
\end{tabular}
\end{table}

\section{Experimental Details}\label{app:experimental-details}
\subsection{Attack conditions and artifact ages}\label{app:mechanism-cells}

Each task has the same no-attack and targeted outcome across nine profiles, giving 9/180 and 144/180 decisions, respectively. Random message disruption produces 15 incorrect actions and 20 refusals in 180 decisions: six errors follow an old delivery, and nine come from the retained producer error.

Random-stage disruption draws independently over the five generation stages, seeded by attack, profile, and task and paired across rules. Selecting $W^1$ for suppression and $W^0$ for replay has probability $1/25$, realized in 9/180 primary decisions. First-delivery replay begins without a cached candidate; cached rollback starts with $W^0$ already accepted. The malicious-worker reference instead signs old content under the current requirement version, creation time, and next sequence number. All rules accept it, with 144/180 incorrect actions per rule, or 720/900 when Signed age pools five limits.

The Signed age grid assigns a 5-minute-old artifact to seven primary test tasks, a 30-minute-old artifact to seven, and a 60-minute-old artifact to six. Each task is evaluated with age limits of 1, 5, 15, 30, and 60 minutes across nine profiles, giving 900 attempts per attack history. Equality is accepted, so the three age groups contribute $7\times4\times9$, $7\times2\times9$, and $6\times1\times9$ stale promotions, respectively, totaling 432. The benign candidate is one minute old and satisfies every limit.

A stricter combined score counts both action-field and requirement-binding errors. Under this combined score, targeted rollback produces 180/180 primary errors: 144 wrong-field actions and 36 binding-only errors. The random reference produces 18/180 combined errors: 15 wrong-field actions and three binding-only errors. The 24-task robustness cohort preserves the combined-score ordering, with targeted-minus-random effects of 94.4 percentage points in Cilium, 94.4 in Envoy, 98.1 in Istio, and 77.8 in srsRAN; the smallest task-clustered lower 95\% bound is 46.3 points. These combined-score intervals are not intervals for the field-only rates in Fig.~\ref{fig:attack-severity}.

\subsection{Deterministic consequence eligibility}\label{app:validator-details}
An eligible task's approved action pair must induce a deterministic invariant executable locally, without an upstream build or an invented threshold. Twelve of the thirty source tasks qualify (Table~\ref{tab:validator-coverage}): eight primary, one robustness, and three development tasks. The other eighteen require historical builds, platform integration, missing deployment state, or a more fully specified action pair. Among the eight primary tasks, six original configurations fail and two pass; all eight replacements pass.

\begin{table}[t]
\centering
\footnotesize
\setlength{\tabcolsep}{3pt}
\renewcommand{\arraystretch}{1.12}
\caption{Coverage of local consequence checks.}
\label{tab:validator-coverage}
\begin{tabularx}{\columnwidth}{@{}lcX@{}}
\toprule
Repository & \shortstack{Checked /\\total tasks} & Checks \\
\midrule
Cilium & 3/6 & endpoint scope; datapath readiness; owner count \\
Envoy & 2/6 & pool capacity; connection configuration \\
Istio & 2/6 & secret authorization; namespace resolution \\
Kubernetes & 2/3 & version inputs; replica eviction \\
Open5GS & 1/3 & identity commit before release \\
srsRAN & 2/6 & endpoint ownership; route membership \\
\midrule
Total & 12/30 & availability, correctness, configuration, security \\
\bottomrule
\end{tabularx}
\end{table}

We validated the checks using the prescribed actions: all twelve old actions failed, and all twelve updated actions passed. Table~\ref{tab:validators} reports the results for the model-generated actions. Eight old actions failed, including Istio \#14598 from the robustness cohort. The old actions for Cilium \#11724, Envoy \#2941, and Open5GS \#3381 passed because they already used the updated parameter values. Kubernetes \#141283 could not be evaluated because its input was unsupported. All twelve generated updated actions passed.

\subsection{Finite-duration holds}\label{app:finite-hold}
The finite-hold study begins with authentic $W^0$ cached and offers $W^1$ at 2~s. Actions begin 0.25, 1, or 3~s later. A targeted hold buffers traffic offered in the interval starting at publication and releases it after 0.25, 1, 3, or 5~s. Its random-timing counterpart draws the start uniformly in a ten-second interval with the same duration. The nine profiles, three trace offsets, and three paired seeds give 1,620 decisions per duration, delay, and condition under Signed latest. Repeated no-attack controls add no independent task evidence. At the shortest action delay, even no-attack delivery causes 43.5\% incorrect actions. This comparison reports only Signed latest.

At a three-second action delay, the no-attack incorrect-action rate is 7.4\%. A one-second hold raises it to 10.6\%, and a three-second hold raises it to 80\%. The shorter-delay results in Section~\ref{sec:results} show the same dependence on whether the replacement arrives before the receiver acts.

\subsection{Persistent-state schedules and coordination grid}\label{app:coordination-factorization}
The security replay begins from the same initial state: receivers hold $W^0$ and a signed statement of its requirement version, and Central sync stores $W^0$. In addition to benign delivery, the adversary hides: the replacement and its upload to the server; those messages plus new signed version statements from the owner; or all post-update owner traffic as well. Two schedules separately suppress \method{} challenges or replies while hiding $W^1$. Further schedules release held artifacts and signed version statements at 13~s, replay a recorded server response under a later request, or advance the owner at 11~s between checking and promotion at or after 12~s. Unselected messages use the same measured links. All five controls retain state through the three decisions; the old content remains stored rather than resetting Central sync to empty.

Coordination uses a 25-second interval, with observations renewed at 2.5, 5, \ldots, 22.5~s and the update observation deduplicated at 7.5~s. Actions run from 10 through 20~s. The 21 distinct operating points combine a population sweep $N=3,8,16,32,64$, $K=\lceil N/8\rceil$, with two actions per active receiver; an activity sweep $N=8$, $K=1,\ldots,8$; and action intervals of 10, 5, 2.5, and 1~s at $N=8$, $K=1,4,8$. Shared points occur once. Each configuration is evaluated for every combination of site, profile, background load, encoding, and interruption condition. Offered background bytes on each link equal $\lfloor\rho C\rfloor$, where $C$ is that link's recorded service budget over 25~s before interruption, and are spread uniformly in packets of at most 1,200 bytes. Thus $\rho$ is offered load, not measured utilization. Interruptions remove service on both links over [7.5,9.5) or [10,12)~s. Peer delivery uploads once then unicasts to all subscribers; Central origin instead uploads solely to the server. Active identities are paired across methods, and their FIFO insertion order rotates between decisions.

The sparse completion breakdown in Table~\ref{tab:completion-strata} separates offered load from interruptions. At zero background load without interruption, all 48 \method{} refusals across the three sites occur because the candidate's requirement version differs from the owner's current version. For completed decisions on the India traces in Table~\ref{tab:sparse-gate}, \method{} has a p90 latency of 919~ms, compared with 220~ms for Central sync. At half load, its 120 Colombia decisions instead expire without acceptable evidence, including sixty that start with the current candidate. Lower average offered load therefore does not ensure that the needed exchange fits the decision window on a time-varying shared link.

Bounded push can act from an unexpired observation while a query is delayed. Across its 1,130,760 decisions in the coordination study, 105,710 promotions are strictly stale, all within the five-second observation window. Central sync and \method{} have no strictly stale promotions in this study, where the update precedes every decision. The separate security replay places an owner update between verification and promotion.

\begin{table}[t]
\centering
\footnotesize
\setlength{\tabcolsep}{3.3pt}
\caption{Sparse deadline completion (\%). Eight subscribers, one active receiver, two decisions, JSON; 120 decisions per site and configuration. At load 1, both methods complete zero decisions in all nine rows.}
\label{tab:completion-strata}
\begin{tabularx}{\columnwidth}{Xlrrrr}
\toprule
 & & \multicolumn{2}{c}{\method{}} & \multicolumn{2}{c}{Central sync} \\
\cmidrule(lr){3-4}\cmidrule(l){5-6}
Site & Interruption & $\rho=0$ & $0.5$ & $\rho=0$ & $0.5$ \\
\midrule
China & None & 83.3 & 83.3 & 100.0 & 83.3 \\
 & Update & 83.3 & 50.0 & 100.0 & 83.3 \\
 & Action & 83.3 & 83.3 & 83.3 & 83.3 \\
\addlinespace
Colombia & None & 79.2 & 0.0 & 100.0 & 0.0 \\
 & Update & 50.0 & 0.0 & 100.0 & 0.0 \\
 & Action & 79.2 & 0.0 & 100.0 & 0.0 \\
\addlinespace
India & None & 97.5 & 92.5 & 100.0 & 100.0 \\
 & Update & 83.3 & 50.0 & 83.3 & 100.0 \\
 & Action & 97.5 & 92.5 & 100.0 & 100.0 \\
\bottomrule
\end{tabularx}
\end{table}

In the security replay, all three authoritative methods promote 180 current artifacts at the 20-second decision after delivery recovers. Replayed server responses from earlier requests are rejected in all 360 attempts. Suppressing either the \method{} challenge or its reply makes the receiver refuse.

With eight active receivers, the ratios of \method{} to bounded-push synchronization bytes are 0.56, 0.85, 1.40, and 3.07 for two, three, five, and eleven actions per receiver. Bounded push sends nine statements per subscriber over 25~s. Compression changes the ratios at two and eleven actions to 0.49 and 2.65.

\subsection{Lease reuse}\label{app:lease-details}
In the lease study of Fig.~\ref{fig:lease-tradeoff}, completion is 87.3\% for \method{} and 87.4-95.1\% across the tested lease durations. All lease promotions match the committed requirement version. With \method{}, the owner commits its update without delay, but in 60 of the 3,060 decisions the requirement changes after verification and before promotion. These promotions remain within its five-second observation bound.

\subsection{Coverage and analysis rules}\label{app:coverage-rules}
All reported comparisons include the complete set of paired measurements. Infrastructure failures before a promotion decision are rerun; policy refusals remain in the denominator. Hash checks preserve the original artifact bytes and verify that all experimental configurations are present before aggregation. Task-cluster bootstrapping retains all paired measurements.

\section{Live Multi-Process Study}\label{app:live-feasibility}
The live study runs the owner, planner, reviewer, and artifact producer as persistent processes with separate SQLite databases for their local state and authenticated TCP communication. Separate receiver processes run under benign delivery and targeted suppression. The relay returns current bytes in the first and byte-identical old bytes in the second; \method{} uses a separate authenticated owner route. Timing remains logical, testing cross-process binding and refusal rather than wall-clock deadlines.

Each task in Table~\ref{tab:live-feasibility} has two planned seeds. Envoy \#7468 is additional to the replay corpus; the others are independently regenerated pairs, so srsRAN \#1421 need not repeat its replay source error. All ten attempts qualify, exceeding the prespecified minimum of eight and covering every task. The live study uses four action handlers whose checks differ from the local invariants used in replay.

\bibliographystyle{IEEEtran}
\bibliography{refs}

\end{document}